\documentclass[twocolumn,prl,superscriptaddress]{revtex4-2}
\usepackage{graphics}
\usepackage{graphicx}
\usepackage{amsfonts}
\usepackage{textcomp}
\usepackage{amssymb}
\usepackage{mathrsfs}
\usepackage{amsmath}
\usepackage{color}
\usepackage{float}
\usepackage{bm}

\begin{document}

\title{Robust Hyperuniform Scaling and Extensive Ground-State Degeneracy in Classical Dimer Models on Topologically Disordered Triangular Networks}
\author{Yufeng Yang}
\affiliation{Department of Polymer Science and Engineering, School of Chemistry and Materials Science, University of Science and Technology of China, Hefei, Anhui, 230026, China}

\author{Duyu Chen}
\email[correspondence sent to: ]{ccdy@ustc.edu.cn}
\affiliation{Department of Polymer Science and Engineering, School of Chemistry and Materials Science, University of Science and Technology of China, Hefei, Anhui, 230026, China}

\begin{abstract}
Imperfections and defects generally either destroy hyperuniformity, characterized by the suppression of (normalized) large-scale density fluctuations, or alter the hyperuniform scaling exponent $\alpha$ of the structure factor $S(k)\sim k^\alpha$ at small wavenumber $k$. Remarkably, we demonstrate that classical dimer coverings on triangular lattices retain the hyperuniform scaling exponent $\alpha=4$ in the presence of topological defects such as dislocations and disclinations, even at substantial defect concentrations. This robustness is closely related to a constraint-induced compensation mechanism, whereby bonds associated with higher-coordination vertices have lower occupation probabilities, suppressing density fluctuations arising from variations in local connectivity. Moreover, the ground-state degeneracy remains extensive, with the configurational entropy per site decreasing only marginally as topological defects are introduced. The simultaneous robustness of hyperuniform scaling and extensive ground-state degeneracy highlights the resilience of constrained dimer systems to topological disorder and provides a promising foundation for exploring nontrivial quantum phases in their quantum counterparts. Our findings suggest a route toward designing hyperuniform materials with robust long-wavelength structural correlations.

\end{abstract}
\maketitle

Classical dimer models describe perfect coverings of networks, in which exactly one edge connected to each vertex of a network is occupied by a dimer~\cite{Kasteleyn1961,Temperley1961,Kasteleyn1963}. This simple local constraint can give rise to substantial structural disorder, extensive configurational degeneracy and nontrivial spatial correlations, making classical dimer models a powerful framework for understanding the finite-temperature physics of frustrated magnets~\cite{Moessner2011,Mossner2003,Raman2005}. Moreover, in quantum magnetism, dimers can represent nearest-neighbor spin-singlet bonds, and quantum resonance among classical dimer configurations can give rise to resonating valence bond (RVB) states that underpin certain quantum spin-liquid phases~\cite{Anderson1973,Rokhsar1988,Moessner2001a,Moessner2001b,Savary2017,Misguich2002}.

Previous works on dimer models have primarily focused on periodic graphs, such as square, honeycomb, triangular, and Kagome lattices~\cite{Temperley1961,Fisher1961,Wang2007,Kasteleyn1963,Wu2006}, whose translational and rotational symmetry facilitate the analysis of covering statistics and spatial correlations~\cite{Fisher1963,Kenyon1997,Fendley2002,Wang2008,Wildeboer2012}. More recently, investigations have extended to dimer models on random graphs and quasiperiodic tilings~\cite{Zdeborova2006,Lloyd2022,Bhola2026,Flicker2020,Bhola2022,Singh2024}. For example, Zdeborov{\'a} and M{\'e}zard investigated the existence and configurational entropy of matchings on random graphs with different connectivity~\cite{Zdeborova2006}. Studies of Penrose tilings have shown that these quasiperiodic networks do not admit perfect dimer coverings~\cite{Flicker2020}. These findings highlight how deviations from lattice periodicity can substantially alter matching properties, raising broader questions about their impact on spatial correlations and the emergence of exotic quantum phases in the corresponding quantum dimer models.

The concept of hyperuniformity provides a powerful framework for uncovering hidden order in systems lacking conventional long-range order and characterizing different types of disorder~\cite{Torquato2003,Torquato2018,Lei2025,Jiao2026,Wang2025,Liu2024}. Hyperuniform many-body systems in $d$-dimensional Euclidean space $\mathbb{R}^d$ are characterized by a structure factor $S(k)$ that vanishes as the wavenumber $k$ approaches zero, or equivalently, a normalized number variance $\sigma^2(R)/R^d$ that vanishes as the radius $R$ of a spherical observation window tends to infinity~\cite{Torquato2003,Zachary2009}. Based on the small-wavenumber scaling $S(k)\sim k^\alpha$, hyperuniform systems are classified into three categories: class I ($\alpha>1$), class II ($\alpha=1$), and class III ($0<\alpha<1$), corresponding to large-$R$ number-variance scalings of $\sigma^2(R)\sim R^{d-1}$, $R^{d-1}\ln R$, and $R^{d-\alpha}$, respectively~\cite{Torquato2018}. In contrast, ordinary disordered systems, such as typical liquids and molecular glasses, are generally nonhyperuniform with $\alpha=0$, while certain systems near critical points exhibit antihyperuniformity, characterized by $\alpha<0$ and enhanced large-scale density fluctuations~\cite{Torquato2018}.   

Recently, Chen et al.~\cite{Chen2025} revealed hyperuniformity as a previously unrecognized form of hidden large-scale structural feature in classical and quantum spin liquids. They further demonstrated that hyperuniformity-based metrics can distinguish quantum spin liquids from competing quantum phases under experimentally relevant conditions, providing a promising approach to screening for candidate quantum spin-liquid materials. In particular, classical dimer coverings on the pristine triangular lattice exhibit a hyperuniform scaling of $S(k)\sim k^4$ at small $k$, i.e., $\alpha = 4$~\cite{Chen2025}.

Topological defects, such as dislocations and disclinations, are particularly intriguing because they modify the connectivity and geometry of the underlying lattice and, in certain quantum models, can exhibit non-Abelian anyon-like properties with potential applications in topological quantum computing~\cite{Bombin2010,You2012,Roberts2024,Google2023}. While imperfections and defects generally either destroy hyperuniformity or alter the hyperuniform scaling $\alpha$~\cite{Kim2018,Chen2021a,Chen2021b,Gabrielli2004,Chen2021c}, it is unclear whether the strict local constraint of perfect dimer coverings may lead to a fundamentally different response to topological defects, preserving the hyperuniform scaling exponent. Equally important is whether extensive ground-state degeneracy survives such disorder, as a large manifold of degenerate dimer configurations provides favorable conditions for the emergence of nontrivial classical and quantum phases~\cite{Ya2024,Mossner2003}.

In this Letter, we introduce topological defects into pristine triangular lattices and investigate the existence, spatial correlations, and configurational degeneracy of perfect dimer coverings on the resulting topologically disordered networks. Remarkably, we find that the hyperuniform scaling $S(k) \sim k^4$ at small wavenumbers is robust against all defect types studied, even at substantial defect concentrations. Moreover, although the configurational entropy per site decreases slightly with increasing defect concentration, the ground-state degeneracy remains extensive.

\begin{figure}[ht!]
\begin{center}
$\begin{array}{c}\\
\includegraphics[width=0.45\textwidth]{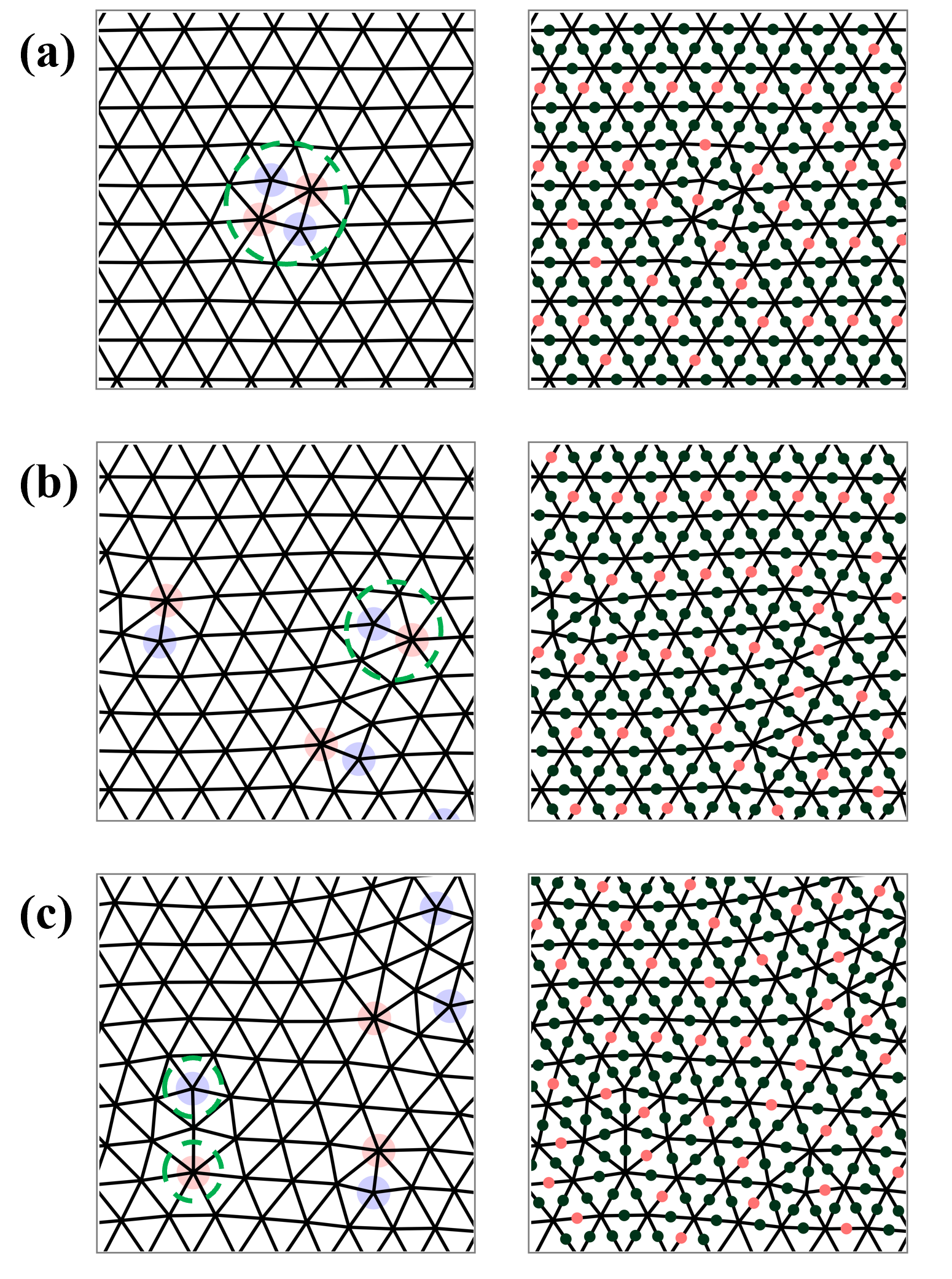} 
\end{array}$
\end{center}
\caption{ Representative configurations of triangular lattices containing different types of topological defects and their perfect dimer coverings: (a) bound dislocations, (b) free dislocations, and (c) disclinations. The left column shows portions of the networks, while the right column shows corresponding perfect dimer coverings on the same networks. In the left panels, solid red and blue circles indicate seven- and five-coordinated vertices, respectively, while dashed green circles mark a pair of bound dislocations in (a), a free dislocation in (b), and disclinations in (c). In the right panels, solid red and dark green circles indicate occupied and unoccupied edges, respectively.} \label{fig_1}
\end{figure}

\textit{Generation of dimer configurations.}--We first introduce bound dislocations, free dislocations, or disclinations into pristine triangular lattices under periodic boundary conditions, following the procedures in a previous work~\cite{Chen2021a}. Each dislocation consists of a neighboring pair of five- and seven-coordinated vertices. A pair of bound dislocations is created by a bond flip, in which the bond along the short diagonal of a rhombus formed by two adjacent triangles is replaced by a bond along its long diagonal, producing two five-coordinated and two seven-coordinated vertices as shown in the left column of Fig. \ref{fig_1}(a). Subsequent bond flips then allow one dislocation to glide away from its partner, resulting in two spatially separated free dislocations, as shown in the left column of Fig. \ref{fig_1}(b). A sequence of appropriately placed bond flips can also separate the five- and seven-coordinated vertices within a dislocation, producing disclinations accompanied by free dislocations, as shown in the left column of Fig. \ref{fig_1}(c). We define the defect concentrations $p$ (for bound and free dislocations) and $q$ (for disclinations) as the number of successful defect-generating transformations divided by the total number of edges in the pristine triangular lattice. We generate large network realizations with $N_e=14400$ edges containing each of the three types of topological defects over a wide range of defect concentrations, extending to $p=0.14$ for bound dislocations, $p=0.04$ for free dislocations, and $q=0.015$ for disclinations.

After introducing topological defects, we relax the vertex positions to obtain the inherent structure of each network while keeping the bond connectivity fixed. Treating each bond as a harmonic spring with the same spring constant $k_b$ and an equilibrium length $a_0$ equal to the bond length of the pristine triangular lattice, we define the total energy of the system as
\begin{equation}
    E = \sum_{e} k_b(a_e - a_0)^2,
\end{equation}
where $a_e$ is the length of bond $e$. We set $a_0=1$ and $k_b=1$, and minimize this energy $E$ using a Monte Carlo procedure that accepts only energy-lowering moves~\cite{Chen2021a}. 

\begin{figure*}[ht!]
\begin{center}
$\begin{array}{c}\\
\includegraphics[width=0.95\textwidth]{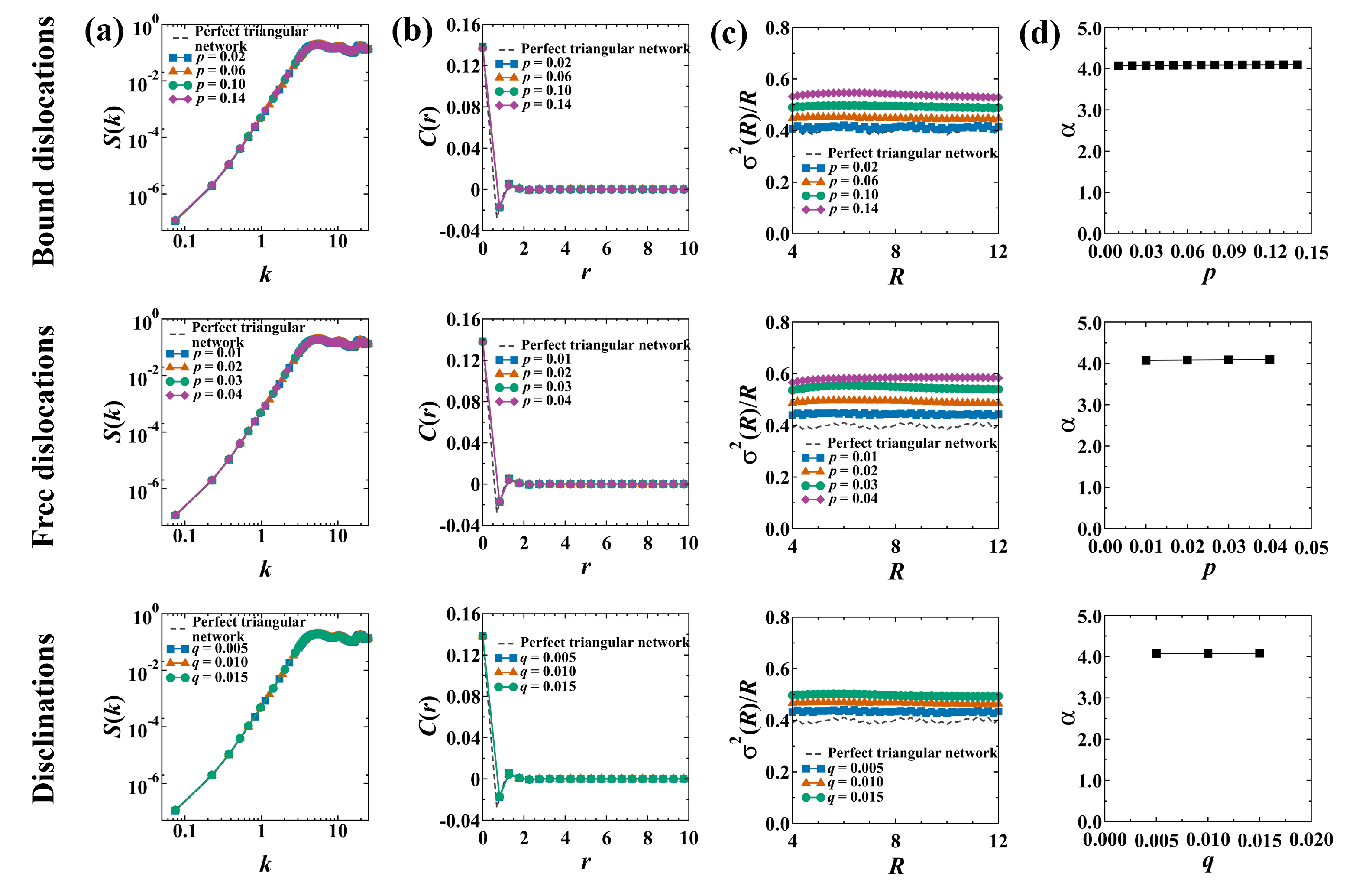} 
\end{array}$
\end{center}
\caption{Spatial correlations of dimer coverings on triangular networks containing different types of topological defects. From top to bottom, the rows correspond to bound dislocations, free dislocations, and disclinations. From left to right, the columns show the (a) structure factor $S(k)$, (b) local number variance $\sigma^2(R)$, (c) dimer–dimer correlation function $C(r)$, and (d) small-wavenumber scaling exponent $\alpha$. Results for the perfect triangular lattice are also included for comparison, as indicated by dashed lines.} \label{fig_2}
\end{figure*}

For each individual network containing topological defects, we first obtain a single perfect dimer covering using the deterministic blossom algorithm~\cite{Edmonds1965,Hagberg2008}. This algorithm progressively pairs vertices by rearranging existing matches when necessary. Starting from this initial perfect dimer covering, we employ a customized implementation of the stochastic worm algorithm to sample additional perfect dimer coverings on the fixed network by temporarily introducing and moving unmatched vertices (i.e., monomers) until the perfect-matching constraint is restored ~\cite{Alet2006,Sandvik2006} (see the Supplemental Material~\cite{SupplementalMaterial} for details). By adapting and integrating these algorithms, we develop an efficient computational framework for exploring the ensemble of perfect dimer coverings on large networks with complex connectivity. The right column of Fig. \ref{fig_1} shows portions of representative dimer coverings on networks containing each of the three types of topological defects.

\textit{Spatial Correlations and Robust Hyperuniform Scaling.}--We characterize the effects of topological defects on the hyperuniformity of dimer coverings on perturbed triangular networks using the structure factor $S(k)$, dimer-dimer pair correlation function $C(r)$, and local number variance $\sigma^2(R)$. In particular, in the context of dimer coverings, the (static) structure factor $S(\bm{k})$ is typically defined as 
\begin{equation}
\begin{split}
    S(\bm{k}) &= \frac{1}{N} \sum_{i,j=1}^N \left(\langle n_i n_j \rangle -  \langle n_{i} \rangle \langle n_{j} \rangle \right) \exp \left(-i\bm{k}\cdot\bm{r}_{ij}\right) \\ &= \frac{1}{N} \sum_{\bm{r}} N_{\mathrm{pair}}(\bm{r}) C(\bm{r}) \exp \left(-i{\bm{k}}\cdot{\bm{r}}\right),
\end{split}
\end{equation}
where $N$ is the number of dimer sites (equal to the number of edges), $n_i=1$ if site $i$ is occupied by a dimer and $n_i=0$ otherwise, and $\langle \cdots\rangle$ denotes ensemble average. Here $N_{\mathrm{pair}}(\bm{r})$ counts the (ordered) pairs of sites separated by displacement $\bm{r}$, and the dimer–dimer pair correlation function $C(\bm{r})$ is obtained by averaging the ensemble covariance of dimer occupations over all such pairs. Henceforth, we consider the angularly averaged structure factor $S(k)$ and correlation function $C(r)$, where $k=|\bm{k}|$ and $r=|\bm{r}|$. For each fixed network, we first compute the one- and two-point dimer occupation probabilities $\langle n_i\rangle$ and $\langle n_i n_j\rangle$ exactly using the Pfaffian formalism based on Kasteleyn matrices, from which we obtain the structure factor and correlation function~\cite{Cimasoni2007}. We then average these quantities over different network realizations at a given defect concentration $p$ or $q$. 

Remarkably, we find that $S(k)$ approaches zero as $k$ goes to zero for all defect types and concentrations investigated, as shown in Fig.~\ref{fig_2}(a), demonstrating the robustness of hyperuniformity against topological disorder. The dimer–dimer correlation function $C(r)$ decays exponentially, as shown in Fig.~\ref{fig_2}(b) (see the Supplemental Material~\cite{SupplementalMaterial} for representative exponential fits), implying that $S(k)$ is analytic near $k=0$ and that its leading scaling exponent $\alpha$ must be a nonnegative even integer. Moreover, although the absolute magnitude of the number variance $\sigma^2(R)$ increases with defect concentration, its asymptotic linear scaling with $R$ at large $R$ remains unchanged, as shown in Fig.~\ref{fig_2}(c), confirming the preservation of class-I hyperuniformity. Together, these results constrain $\alpha$ to positive even integers. To determine the exact value of $\alpha$, we analyze the long-time decay of the excess diffusion spreadability~\cite{Torquato2021, Wang2022,Hi24,Chen2025} and obtain $\alpha\approx 4$ for all systems studied, as shown in Fig.~\ref{fig_2}(d). Combined with the analyticity argument, these results provide compelling evidence that the hyperuniform scaling $\alpha=4$ persists even in the presence of substantial topological disorder. This striking robustness is closely related to a constraint-induced compensation mechanism arising from the perfect-matching condition that exactly one edge connected to each vertex must be occupied by a dimer. Consequently, vertices with higher coordination numbers have lower average occupation probabilities, compensating for density fluctuations of dimers introduced by variations in local connectivity. Our findings reveal an unexpected robustness of hyperuniform scaling against topological disorder, highlighting the resilience of close-packed dimer systems to substantial structural perturbations.

\begin{figure}[ht!]
\begin{center}
$\begin{array}{c}\\
\includegraphics[width=0.4\textwidth]{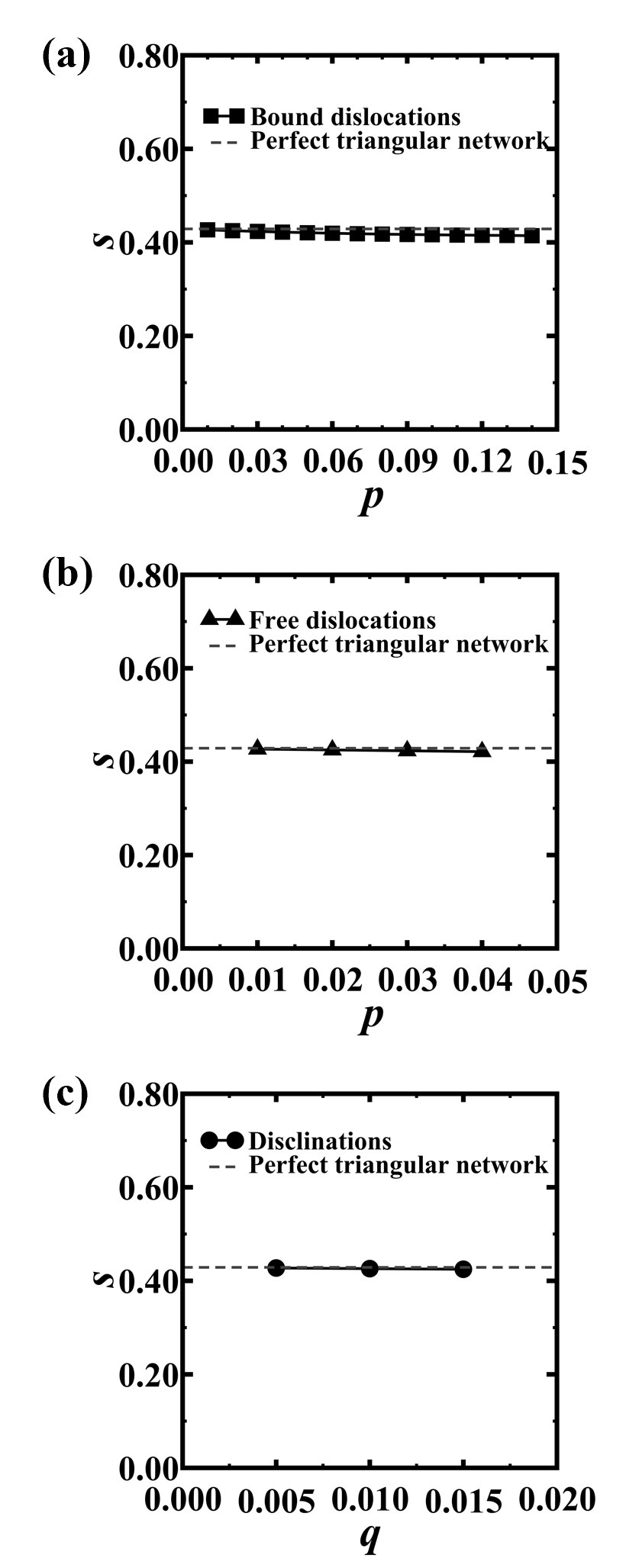} 
\end{array}$
\end{center}
\caption{(Color online) Configurational entropy per vertex as a function $s$ of defect concentration $p$ or $q$ for triangular networks with $N_e=14400$ edges containing (a) bound dislocations, (b) free dislocations, and (c) disclinations. Dashed lines indicate the corresponding value for the perfect triangular lattice.} \label{fig_3}
\end{figure}

\textit{Extensive ground-state degeneracy.}--We next investigate the effect of topological defects on the ground-state degeneracy of classical dimer coverings. To quantify the number of accessible configurations, we calculate the configurational entropy per vertex,
\begin{equation}
s=\frac{\overline{\ln Z}}{N_v},
\end{equation}
where $Z$ is the total number of perfect dimer coverings of a given network realization, computed exactly using the Pfaffian formalism, $N_v$ is the number of vertices, and the overbar denotes averaging over network realizations at a fixed defect concentration. As shown in Fig.~\ref{fig_3}, the configurational entropy per vertex decreases only slightly with increasing defect concentration for all three types of topological defects, remaining above 0.4 even at the highest concentrations investigated. For comparison, the perfect triangular lattice has a configurational entropy per vertex $s_0\approx0.4287$ at the same system size, essentially identical to the corresponding thermodynamic-limit value $s_0\approx 0.4286$~\cite{Fendley2002}. This remarkable robustness provides strong evidence that the ground-state degeneracy remains extensive, with the number of allowed dimer coverings growing exponentially with system size.

\begin{figure}[ht!]
\begin{center}
$\begin{array}{c}\\
\includegraphics[width=0.48\textwidth]{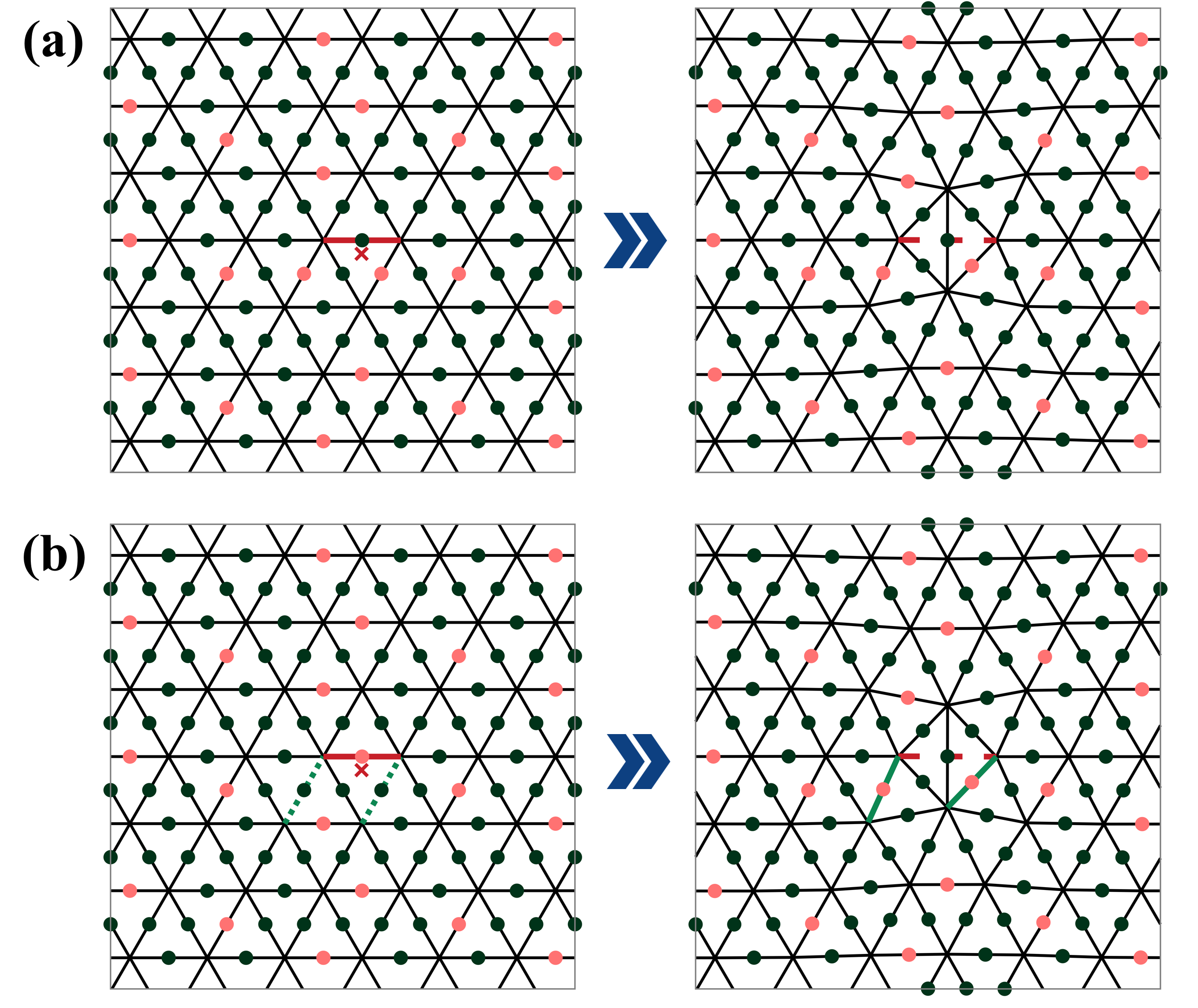} 
\end{array}$
\end{center}
\caption{(Color online) Two mechanisms by which perfect dimer coverings accommodate the formation of bound dislocations. (a) When an unoccupied edge is removed, the original dimer covering trivially remains valid. (b) When an occupied edge is removed, a local rearrangement of dimers, such as a plaquette flip, can restore a perfect covering.} \label{fig_4}
\end{figure}

To illustrate how dimer coverings accommodate topological defects, we consider a representative network containing bound dislocations in Fig.~\ref{fig_4}. When a removed edge is unoccupied, the original dimer covering remains valid without any rearrangement, as shown in Fig.~\ref{fig_4}(a). However, this trivial preservation mechanism alone is insufficient to explain the persistence of extensive ground-state degeneracy, particularly at high defect concentrations. Importantly, even when a removed edge is occupied, local dimer rearrangements can restore a valid covering. One such mechanism is the plaquette flip~\cite{Moessner2001a} shown in Fig.~\ref{fig_4}(b), in which two dimers occupying opposite edges of a four-edge plaquette are shifted to the other pair of opposite edges. Similar mechanisms can accommodate free dislocations and disclinations. These local rearrangements provide additional configurational flexibility, offering a possible microscopic explanation for the persistence of an exponentially large number of perfect dimer coverings despite substantial topological disorder.

In summary, we have demonstrated that classical dimer coverings on topologically disordered triangular lattices exhibit remarkable robustness in both their long-wavelength structural correlations and ground-state degeneracy across defect types and concentrations. Despite substantial changes in network connectivity and geometry caused by dislocations and disclinations, the hyperuniform scaling exponent $\alpha=4$ remains unchanged, going beyond the mere preservation of hyperuniformity. Moreover, extensive ground-state degeneracy persists even at substantial defect concentrations, demonstrating that strong suppression of long-wavelength density fluctuations can coexist with an exponentially large manifold of accessible configurations. Importantly, the persistence of extensive ground-state degeneracy under topological disorder preserves an exponentially large manifold of dimer configurations, motivating the exploration of exotic quantum phases, including quantum spin liquids, in the corresponding quantum dimer models. More broadly, our results establish a route toward designing hyperuniform systems with robust long-wavelength correlations and rich configurational landscapes.

\begin{acknowledgments}
We thank the support from the startup fund provided by the University of Science and Technology of China and from the National Natural Science Foundation of China (NSFC). 
The numerical calculations in this paper have been done on the supercomputing system in the Supercomputing Center of University of Science and Technology of China. 
\end{acknowledgments}

%

\end{document}